\documentclass[prl,twocolumn,amsmath,amssymb,aps,superscriptaddress,preprintnumbers]{revtex4-2}

\usepackage{graphicx}
\usepackage{braket,slashed,changepage,placeins,multirow,colortbl,makecell,mathtools,array}
\usepackage{xspace}
\usepackage{enumitem}
\usepackage[svgnames]{xcolor}
\usepackage[T1]{fontenc}
\usepackage[utf8]{inputenc}
\usepackage{float}  
\usepackage[colorlinks=true,citecolor=blue,urlcolor=blue,linkcolor=blue,anchorcolor=blue]{hyperref}
\usepackage{bbm}

\def\nn{{\nonumber}}

\usepackage{lipsum}

\usepackage{marginnote}

\usepackage{xcolor}
\usepackage[normalem]{ulem}
\begin{document}
	
\preprint{LA-UR-26-31238}

\title{Connecting Nuclear Tomography to Jet Transport}

\author{John Terry}
\email{terryj@anl.gov}
\affiliation{Physics Division, Argonne National Laboratory, Lemont, Illinois 60439, USA}

\author{Ivan Vitev}
\email{ivitev@lanl.gov}
\affiliation{Theoretical Division, Los Alamos National Laboratory, Los Alamos, NM 87545, USA}

\begin{abstract}
How the jet transport coefficient $\hat q$ varies across nuclear matter remains an open question in QCD. In the quark-gluon plasma it is taken to follow the local density, but in cold nuclei it is constrained only through geometric averages, leaving its spatial dependence untested. We relate $\hat q$ to coherent deeply virtual Compton scattering (DVCS) on nuclei, where rescattering of the struck quark generates nuclear-enhanced power corrections. We find that the spatial distribution of jet transport leaves an imprint on the nuclear diffraction pattern. We show that the Electron-Ion Collider can test whether it follows the local density.
\end{abstract}

\maketitle
\noindent \textbf{\textit{Introduction:}}
As an energetic parton traverses nuclear matter, it acquires transverse momentum at a rate set by the jet transport coefficient $\hat q$~\cite{Baier:1996kr,Baier:1996sk,Zakharov:1996fv,Gyulassy:2000er}. In the quark-gluon plasma (QGP) $\hat q$ is a central property of the medium~\cite{Gyulassy:2003mc,JET:2013cls,JETSCAPE:2021ehl}. Its extraction from jet quenching ties it to the local temperature or density of a hydrodynamic medium, giving between $1$ and $2$~GeV$^2$/fm for a 10~GeV quark at the highest temperatures reached at RHIC and the LHC. 
In cold nuclei the same coefficient governs transverse-momentum broadening~\cite{Guo:1998rd,Johnson:2000dm,Kang:2008us,Liang:2008vz,Alrashed:2021csd} and the resummed nuclear-enhanced power corrections to inclusive scattering~\cite{Qiu:2003vd,Qiu:2004da}. Hadron attenuation and inclusive structure functions in deep inelastic scattering on nuclei yield a range $0.024$ to 0.12~GeV$^2$/fm for large nuclei~\cite{Arleo:2003jz,Qiu:2003vd,Deng:2009ncl}, a global analysis of transverse-momentum broadening and nuclear structure functions finds a dependence on the momentum fraction and the hard scale~\cite{Ru:2019qvz}, and new probes have been proposed~\cite{Li:2020zbk,Fu:2024pic,Barata:2024wsu}. See also Refs.~\cite{HERMES:2009uge,Accardi:2009qv,Vitev:2007ve,Xing:2012ii,Kang:2026oyh}. In the QGP $\hat q$ at each point is taken to be set by the local density of the medium~\cite{JET:2013cls}. In cold nuclei it is taken either to be uniform~\cite{Qiu:2003vd,Ru:2019qvz} or to follow the nucleon density~\cite{Deng:2009ncl}.

Despite decades of experimental and theoretical studies of parton propagation in QCD matter, little is known about the spatial dependence of $\hat q$. In both media, existing measurements primarily constrain averages over the paths traversed by energetic partons.
In the higher-twist approach to multiple scattering~\cite{Luo:1994np,Guo:1998rd,Fries:1999jj,Guo:2000nz,Wang:2001ifa,Kang:2013raa,Fu:2023jqv}, the reduction of $\hat q$ to the local nucleon density~\cite{Casalderrey-Solana:2007xns} holds only for a very large nucleus, and a model estimate finds deviations above a factor of two~\cite{Osborne:2002st}.
In the plasma, corrections from flow, gradients and the boundaries of the medium are only now topics of extensive studies~\cite{He:2020iow,Sadofyev:2021ohn,Carrio:2026bzc}.

\begin{figure}[t]
\centering
\includegraphics[width=\columnwidth]{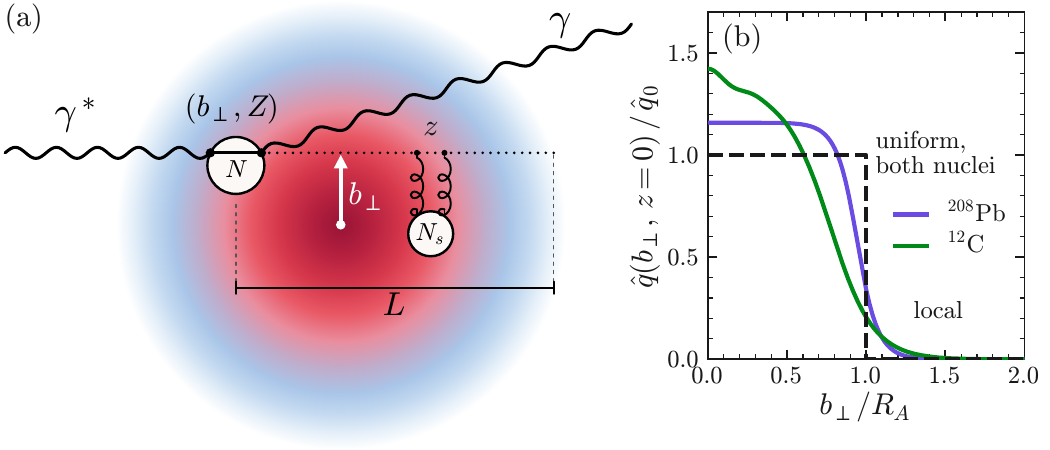}
\caption{(a) Coherent DVCS on a nucleus. The struck nucleon $N$ sits at transverse position $b_\perp$ and longitudinal position $Z$, and the gluon field strengths of spectator nucleons $N_s$ are inserted on the struck-quark line at positions $z>Z$ along the path of length $L$ to the nuclear surface. (b) Transport coefficient in the transverse plane through the center of the nucleus, $\hat q(b_\perp,z=0)/\hat q_0$, versus $b_\perp/R_A$ for $^{12}$C and $^{208}$Pb, for local transport (solid) and uniform transport (dashed) as defined in Eq.~\eqref{eq:profiles}.}
\label{fig:profiles}
\end{figure}

An independent avenue for exploring the spatial structure of nuclear matter has emerged from the study of hard exclusive processes.
Generalized parton distributions (GPDs)~\cite{Muller:1994ses,Ji:1996ek,Ji:1996nm,Radyushkin:1996nd,Radyushkin:1997ki} enter deeply virtual Compton scattering (DVCS) through a factorization theorem~\cite{Collins:1998be,Ji:1998xh}, and their Fourier transform in the momentum transfer gives the distribution of partons in transverse position~\cite{Burkardt:2000za,Burkardt:2002hr,Diehl:2002he}. See Refs.~\cite{Diehl:2003ny,Belitsky:2005qn} for reviews. Coherent DVCS on nuclei, where the target stays intact, extends this program to nuclear matter~\cite{Berger:2001zb,Kirchner:2003wt,Guzey:2003jh,Freund:2003ix,Scopetta:2004kj,Fucini:2018gso,Frankfurt:2011cs}, with measurements at HERMES~\cite{HERMES:2009xsg} and CLAS~\cite{CLAS:2017udk}, a first tomographic image of helium-4~\cite{Martinez-Fernandez:2026web}, and a central role expected for the Electron-Ion Collider (EIC)~\cite{Accardi:2012qut,AbdulKhalek:2021gbh}. Tomography and transport have nevertheless developed largely independently.
Nuclear GPD analyses work at leading twist, and the kinematic power corrections computed for DVCS~\cite{Braun:2011zr,Braun:2012hq,Martinez-Fernandez:2026web} are not enhanced by the size of the nucleus. Off-forward parton distributions appear when the twist-four matrix elements of multiple scattering are factorized~\cite{Osborne:2002st}, and at small values of the Bjorken variable $x_B$ both broadening and nuclear diffraction are governed by the dipole cross section~\cite{Johnson:2000dm,Raufeisen:2003zk,Kowalski:2007rw,Kopeliovich:2010aa,Toll:2012mb,Mantysaari:2022sux}. A connection within collinear GPD factorization, which applies at moderate $x_B$, has been missing, and to our knowledge no exclusive process has yet constrained nuclear transport properties there.

In this Letter we provide that connection.
The quark struck in coherent nuclear DVCS rescatters on other nucleons along its path through the nucleus, which generates power corrections enhanced by the nuclear size~\cite{Terry:2026nnj,Terry:inprep}. We show that these corrections are controlled by the operator that defines $\hat q$, resum the gluon field-strength insertions to all orders for independent scattering, and recover the resummed power corrections to inclusive deep inelastic scattering in the forward limit~\cite{Qiu:2003vd}.
Because the momentum transfer is conjugate to the impact parameter, the rescattering term images the transport accumulated downstream of each production point.
Coherent DVCS thereby tests, in a static medium whose density profile is known, the local-density scaling on which extractions of $\hat q$ in the quark-gluon plasma also rest.
We give predictions for $^{208}$Pb and $^{12}$C at the EIC, for transport that follows the nucleon density and for a uniform transport coefficient.

\noindent \textbf{\textit{Power corrections in deep inelastic scattering:}}
In deep inelastic scattering on a nucleus, a quark struck in one nucleon can exchange a pair of gluons with another nucleon on its way out of the nucleus.
Each pair costs $\sim \Lambda_{\rm QCD}^2/Q^2$, with $Q^2$ the virtuality of the exchanged photon, but the integral over its position along a path of length $L$ returns a factor of order $\Lambda_{\rm QCD}L\propto A^{1/3}$ for a nucleus of mass number $A$, so the correction is of relative order $(\Lambda_{\rm QCD}^2/Q^2)A^{1/3}$~\cite{Luo:1994np,Qiu:2003vd}. 

The nonperturbative function that controls the strength of these corrections is the jet transport coefficient.
For a quark struck in a nucleon at transverse position $b_\perp$ and longitudinal rest-frame position $Z$, it is
\begin{align}
& \hat q\big(b_\perp,z\big)=-\frac{g_s^2M}{2N_c\,\bar n\cdot P}\,g_\perp^{\alpha\beta}\int_{-\infty}^{\infty}d(n\cdot\tilde z) \nn \\
&\times \Big\langle\operatorname{tr}_c\Big[\bar n\cdot F_\alpha\big(\tfrac{\bar n}{2}\,n\cdot z+b_\perp\big) \bar n\cdot F_\beta\big(\tfrac{\bar n}{2}\,n\cdot\tilde z+b_\perp\big)\Big]\Big\rangle,
\label{eq:qhat-operator}
\end{align}
with gauge links understood, where $n$ and $\bar n$ are light-cone vectors with $n\cdot\bar n=2$, $\bar n\cdot P$ is the large component of the nucleon momentum $P$, $M$ is the nucleon mass, and $\langle\cdots\rangle$ is the normalized expectation value in the medium of spectator nucleons at fixed geometry.
We use light-cone gauge with a retarded boundary condition, in which each gluon insertion on the struck-quark line is a transverse field strength $\bar n \cdot F_{\alpha} \equiv \bar n^\beta \cdot F_{\alpha \beta}$ .
The pair sits at light-cone distance $n\cdot z$ downstream of the struck nucleon. We label $\hat q$ by the rest-frame position of the pair, $z=Z+(\bar n\cdot P/2M)\,n\cdot z$, and normalize it per unit rest-frame path length, $d\ell=(\bar n\cdot P/2M)\,d(n\cdot z)$.
Eq.~\eqref{eq:qhat-operator} is the collinear twist-four correlator, at zero gluon momentum fraction, that controls transverse-momentum broadening in semi-inclusive deep inelastic scattering and the Drell-Yan process~\cite{Guo:1998rd,Kang:2008us,Ru:2019qvz}.

In terms of $\hat q$, the structure function with its length-enhanced twist-four term evaluates to
\begin{align}
F_1^A(x_B,Q^2)\simeq{}&\frac12\sum_qe_q^2\bigg[A\,f_{q/N}(x_B)+\frac{x_B}{Q^2}\,\frac{\partial f_{q/N}}{\partial x}(x_B)\nonumber\\
\times \int d^2b_\perp & \,dZ\,\rho_A(b_\perp,Z)\int_Z^{\infty}dz\,\hat q(b_\perp,z)\bigg],
\label{eq:dis-twist4}
\end{align}
where $f_{q/N}$ is the quark distribution of the nucleon at the scale $Q$, $e_q$ is the quark charge, the sum runs over quarks and antiquarks, and $\rho_A$ is normalized to $A$.
Eq.~\eqref{eq:dis-twist4} holds for color-singlet pairs supplied by uncorrelated spectator nucleons, with a correlation length short compared with $L$. Higher orders in the pairs exponentiate into a shift of the momentum fraction at which $f_{q/N}$ is sampled~\cite{Qiu:2003vd}.

\noindent \textbf{\textit{Jet transport in coherent DVCS:}}
We now connect Eq.~\eqref{eq:dis-twist4} with coherent DVCS, $e+A\to e+\gamma+A$.
Its cross section is controlled by the Compton tensor.
At leading power the Compton tensor factorizes into a perturbative coefficient and GPDs~\cite{Collins:1998be,Ji:1998xh}. For a nucleon, at tree level,
\begin{align}
\mathcal T_N^{\mu\nu}& (\xi,t,Q)= i\sum_qe_q^2\int dx \nn \\
&  \qquad \times \Big[  -g_\perp^{\mu\nu}\,\hat C_V^{(0)}(x,\xi,Q)\,\Phi_{V,q/N}(x,\xi,t;Q) \nn \\
& \qquad  \quad +i\epsilon_\perp^{\mu\nu}\,\hat C_{\tilde V}^{(0)}(x,\xi,Q)\,\Phi_{\tilde V,q/N}(x,\xi,t;Q)\Big],
\label{eq:LP}
\end{align}
where $t$ is the squared momentum transfer, the skewness $\xi\simeq x_B/2$ and the momentum fraction $x$ are defined per nucleon. 
The functions $\Phi_{V,q/N}$ and $\Phi_{\tilde V,q/N}$ are the vector and axial-vector projections of the quark correlator of the nucleon at the scale $Q$, parametrized by the GPDs $H_{q/N}$, $E_{q/N}$ and $\tilde H_{q/N}$, $\tilde E_{q/N}$, respectively, and $\hat C_{V/\tilde V}^{(0)}$ are the tree-level hard coefficients.
In the static impulse approximation, a nucleon at transverse position $b_\perp$ and longitudinal position $Z$ contributes with the phase $e^{i\Delta_\perp\cdot b_\perp+2i\xi MZ}$, where $\Delta_\perp$ is the transverse momentum transfer, with $-t\simeq\Delta_\perp^2+4\xi^2M^2$, so at leading power the Compton tensor of the nucleus is Eq.~\eqref{eq:LP} times the nuclear form factor.

In coherent DVCS both currents act on the same nucleon, and the gluon fields of the other nucleons act along the light ray from that nucleon to the nuclear surface, including beyond the point where the real photon is emitted.
A spectator nucleon contributes coherently when it lies within the Ioffe length, $\sim 1/(M|\xi|)$, of the struck nucleon. Inside the diffractive peak of a nucleus of radius $R_A$, where $|\xi|MR_A\lesssim1$, this length exceeds the nuclear size. The entire remaining path then contributes, with the gluon pairs at zero longitudinal momentum fraction.
Because the nucleon is small compared with the nucleus, we evaluate the path at its center, and its intrinsic structure remains in its GPD at momentum transfer $t$.
In the region where power corrections are significant and $(\Lambda_{\rm QCD}^2/Q^2)A^{1/3}$ is of order one, we sum the pairs to all orders, which exponentiates for independent scattering.
The part of the exponent enhanced by the remaining path shifts the second argument of the hard coefficients in Eq.~\eqref{eq:LP}, and the Compton tensor of the nucleus becomes
\begin{widetext}
\begin{align}
\mathcal T_A^{\mu\nu}(\xi,t,Q)\simeq{}& i\sum_qe_q^2\int d^2b_\perp\,dZ\,\rho_A(b_\perp,Z) e^{i\Delta_\perp\cdot b_\perp+2i\xi MZ}\int dx \Big[-g_\perp^{\mu\nu}\,\hat C_V^{(0)}\big(x,\xi+\Delta x(b_\perp,Z),Q\big) \Phi_{V,q/N}(x,\xi,t;Q)\nonumber\\
&+i\epsilon_\perp^{\mu\nu}\,\hat C_{\tilde V}^{(0)}\big(x,\xi+\Delta x(b_\perp,Z),Q\big) \Phi_{\tilde V,q/N}(x,\xi,t;Q)\Big],
\label{eq:shift}
\end{align}
\end{widetext}
where
\begin{equation}
\Delta x(b_\perp,Z)=\frac{x_B}{Q^2}\int_Z^{\infty}dz\,\hat q(b_\perp,z)\,,
\label{eq:delta-x}
\end{equation}
is the shift generated by partonic rescattering on the background gluon field, governed by the jet-transport coefficient integrated between the struck nucleon and the nuclear surface. It scales as $\Lambda_{\rm QCD}^2 A^{1/3}/Q^2$. The  first-order term in $\Delta x$ is the contribution of one pair, or twist four.
The GPD is thus sampled at a larger momentum fraction, by an amount that depends on the impact parameter through both the local transport and the remaining path. In deriving Eq.~\eqref{eq:shift} we follow the established treatment of nuclear-enhanced power corrections~\cite{Luo:1994np,Qiu:2003vd,Qiu:2004da} and retain the contributions that grow with the path length of the struck quark, which exponentiate into the shift of Eq.~\eqref{eq:delta-x}.

Equations~\eqref{eq:shift} and \eqref{eq:delta-x} are the central result of this Letter and express the nuclear-enhanced power corrections to coherent DVCS through the operator that defines $\hat q$. At first order in $\Delta x$, the twist-four term is the product of the tree-level hard coefficient, the derivative of the GPD (after an integration by parts in $x$), and the accumulated transport.  In direct correspondence with Eq.~\eqref{eq:dis-twist4}, in the forward limit its imaginary part reproduces the second term of that equation.
The sensitivity of coherent DVCS to the spatial distribution of jet transport originates from the phase $e^{i\Delta_\perp\cdot b_\perp}$. In Eq.~\eqref{eq:dis-twist4}, as in broadening, $\hat q$ is integrated over the geometry with unit weight, whereas in Eq.~\eqref{eq:shift} it is weighted by this phase, so the dependence on $t$ records where in the transverse plane the transport takes place.
The sensitivity of coherent DVCS to the spatial distribution of jet transport originates from the phase $e^{i\Delta_\perp\cdot b_\perp}$.
\noindent \textbf{\textit{Models for jet transport:}} We compare two profiles for the transport coefficient (Fig.~\ref{fig:profiles}),
\begin{align}
\hat q(b_\perp,z)&=\hat q_0\,\frac{\rho_A(b_\perp,z)}{\rho_0}&&\text{(local)},\nonumber\\
\hat q(b_\perp,z)&=\hat q_0\,\theta\Big(R_A-\sqrt{b_\perp^2+z^2}\Big)&&\text{(uniform)},
\label{eq:profiles}
\end{align}
where $\rho_0=3/(4\pi r_0^3)$ with $r_0=1.2$~fm is a reference density, and $R_A=\sqrt{5/3}\,\langle r^2\rangle_A^{1/2}$ is the radius of the uniform sphere that has the same root-mean-square radius as the nucleus, $7.06$~fm for $^{208}$Pb and $2.98$~fm for $^{12}$C.
For local transport, $\hat q$ follows the nucleon density, as expected for a dilute medium~\cite{Osborne:2002st,Deng:2009ncl}, and the rescattering term at each impact parameter scales as the square of the nuclear thickness.
For uniform transport, $\hat q$ is constant inside the nucleus, and the rescattering term scales as the thickness times the remaining path.
In both cases the struck nucleons are distributed according to the measured density $\rho_A$, which the leading-twist $t$ distribution fixes, so the rescattering term has $\hat q_0$ as its only free parameter.

The two profiles differ only where the nuclear density departs from that of a uniform sphere, as Fig.~\ref{fig:profiles}(b) shows.
In $^{208}$Pb the density is nearly constant over most of the nucleus and falls only in a surface layer, so local and uniform transport coincide except near the edge.
In $^{12}$C there is no such plateau. The density, and with it local transport, is highest at the center and falls throughout the nucleus~\cite{DeVries:1987atn}. The two profiles give similar corrections inside the coherent peak and separate near the first diffractive minimum, at $|t_1|\simeq0.017$~GeV$^2$ in $^{208}$Pb and $0.13$~GeV$^2$ in $^{12}$C, where the leading-twist amplitude vanishes and the rescattering term remains. Interestingly, while the large distances traversed by energetic quarks in heavy nuclei enhance the effects of multiple scattering, the nearly uniform density of their interior limits the sensitivity to the spatial dependence of $\hat q$. Light nuclei offer a distinct advantage in this respect.

\begin{figure}[t]
    \centering
    \includegraphics[width=\columnwidth]{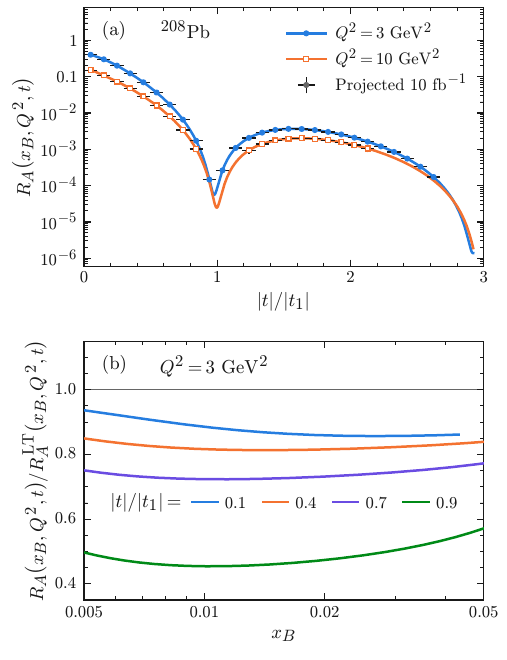}
    \caption{(a) Nuclear modification ratio $R_A$ of Eq.~\eqref{eq:nuclear_modification} at the EIC, for beam energies of $10\times110~\mathrm{GeV}$ as a function of $|t|/|t_1|$. Here $x_B=0.02$. The points show projected statistical uncertainties for an integrated luminosity of $10~\mathrm{fb}^{-1}$ per nucleon. (b) Ratio of $R_A$ for the local transport model, and $R_A$ of the leading-twist prediction, plotted against $x_B$.}
    \label{fig:nuclear_modification}
\end{figure}

\noindent \textbf{\textit{Observable and Prediction:}} The cross section for $e+A\to e+\gamma+A$ is differential in $x_B$, $Q^2$, $t$ and the azimuthal angle $\phi$ of the photon, and it receives contributions from the Bethe-Heitler process, from DVCS and from their interference~\cite{Belitsky:2001ns}. For a spin-zero nucleus such as $^{12}$C or $^{208}$Pb, the axial-vector term of Eq.~\eqref{eq:shift} vanishes and the Compton tensor reduces to a single Compton form factor, given by the vector term with the GPD $H_{q/N}$ averaged over protons and neutrons.

For numerical predictions we take the nucleon GPD $H$ from the Goloskokov-Kroll model~\cite{Goloskokov:2007nt,Kroll:2012sm} at tree level, nucleon densities obtained from the measured charge densities~\cite{DeVries:1987atn} by removing the size of the nucleon, and two standard extractions of $\hat q_0$ in cold nuclei: that of Ref.~\cite{Qiu:2003vd}, $\hat q_0=0.12$~GeV$^2$/fm independent of $x_B$ and $Q^2$, which we refer to as QV, and that of Ref.~\cite{Ru:2019qvz}, about ten times smaller at these kinematics, which we refer to as RKWXZ. For QV each path is shortened by $3r_0/4$, the mean path in a single nucleon, which for a uniform sphere reproduces the dependence on $A^{1/3}-1$ of Ref.~\cite{Qiu:2003vd}. Figure~\ref{fig:nuclear_modification} uses RKWXZ.
We consider 10~GeV electrons on ions of 110~GeV per nucleon at the EIC.

Figure~\ref{fig:nuclear_modification} shows the ratio of the coherent cross section on $^{208}$Pb to the cross section on the proton at the same $x_B$, $Q^2$ and $t$, integrated over $\phi$,
\begin{equation}
R_A(x_B,Q^2,t)=\frac{1}{A^2}\,\frac{d\sigma_A/dx_B\,dQ^2\,dt}{d\sigma_p/dx_B\,dQ^2\,dt}\,.
\label{eq:nuclear_modification}
\end{equation}
Its dependence on $t$ [Fig.~\ref{fig:nuclear_modification}(a)] is the diffraction pattern of the nucleus: a forward peak, a first minimum at $|t_1|$, and a second lobe three orders of magnitude lower.
$R_A$ lies below one at small $|t|$ because the Bethe-Heitler term, which scales as $Z^2$ rather than $A^2$, is a smaller share of the cross section of the nucleus than of the proton~\cite{Kirchner:2003wt,Freund:2003ix}.

Figure~\ref{fig:nuclear_modification}(b) shows the effect of rescattering as the ratio of $R_A$ to its leading-twist value.
It lowers the cross section at every $x_B$, and by more at larger $|t|$. At $x_B=0.02$ and $Q^2=3$~GeV$^2$ the cross section is $0.87$ of its leading-twist value at the smallest $|t|$ and $0.40$ just below the first minimum. Close to the minimum the ratio is dominated by the displacement of the zero.
The growth of the suppression with increasing $|t|$ has a geometric origin.
Quarks struck near the center of the nucleus have the longest paths, so the rescattering term is concentrated at smaller impact parameter than the nuclear thickness, and its Fourier transform falls more slowly with $|t|$.
Two effects contribute to this correlation between the suppression and $t$: the path length, which is present for any transport profile, and the dependence of $\hat q$ on the nucleon density, which is present only for local transport.
The challenge is to separate density dependence from the path-length effect.

\begin{figure}[t]
    \centering
    \includegraphics[width=\columnwidth]{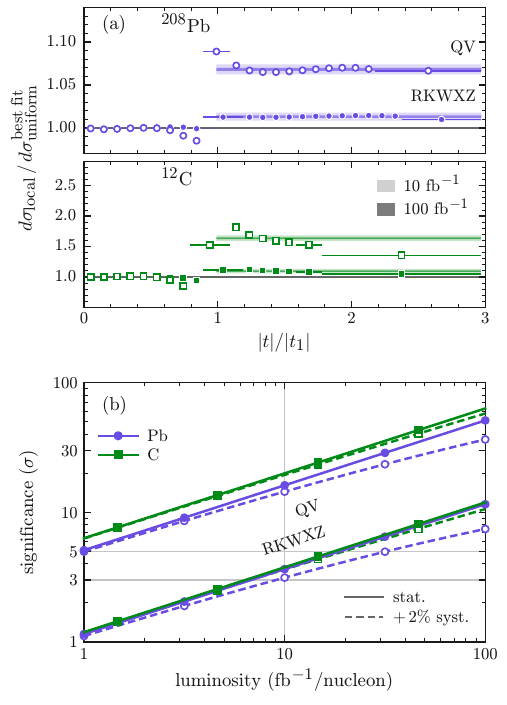}
    \caption{
Projected sensitivity to the spatial dependence of jet
transport at the EIC.
(a) Cross section for local transport divided by that for
the best-fit uniform transport.
The bands show the ratio integrated over each diffraction
lobe, with statistical uncertainties for integrated
luminosities of $10$ and $100~\mathrm{fb}^{-1}$ per nucleon.
(b) Significance with which uniform transport is disfavored
versus integrated luminosity, with statistical uncertainties
(solid) and an additional $2\%$ uncorrelated systematic
uncertainty per bin (dashed). Results are shown for the QV and RKWXZ extractions of $\hat q_0$.
}
\label{fig:transport_sensitivity}
\end{figure}

Figure~\ref{fig:transport_sensitivity} addresses whether data can tell them apart.
We generate pseudo-data for local transport, for $0.005<x_B<0.05$, $2<Q^2<12$~GeV$^2$ and $|t|$ up to the second diffractive minimum, and fit them with uniform transport, with $\hat q_0$ and one normalization of the nucleon amplitude per bin in $x_B$ and $Q^2$ left free.
For RKWXZ, the uniform fit to the $^{208}$Pb pseudo-data overestimates $\hat q_0$ by about a third. The uniform model compensates for the assumed spatial profile by increasing the overall strength of jet transport.

Despite this bias, the uniform fit reproduces the entire forward peak to within one part in a thousand, as shown in Fig.~\ref{fig:transport_sensitivity}(a).
Beyond the first minimum the local cross section rises above the uniform fit, for RKWXZ by $1.3\%$ in $^{208}$Pb and by $10\%$ in $^{12}$C when integrated over the second diffraction lobe.
This excess is the imprint of the density dependence of $\hat q$ on the diffraction pattern, and it is larger in the light nucleus because its density is less uniform.
With 10~fb$^{-1}$ per nucleon the second lobe is measured to $0.5\%$ in $^{208}$Pb and $4\%$ in $^{12}$C, so the excess is resolved in both nuclei.
For QV the excess grows to $6.8\%$ in $^{208}$Pb and $64\%$ in $^{12}$C.

Figure~\ref{fig:transport_sensitivity}(b) shows the significance with which uniform transport is disfavored when all bins are fitted.
For RKWXZ with statistical uncertainties it reaches $3.7\sigma$ in $^{208}$Pb and $3.8\sigma$ in $^{12}$C at 10~fb$^{-1}$ per nucleon, and exceeds $11\sigma$ in both at 100~fb$^{-1}$.
An additional uncorrelated uncertainty of 2\% per bin lowers these to $3.1\sigma$ and $7.4\sigma$ in $^{208}$Pb, where the effect is small, and to $3.6\sigma$ and $10.6\sigma$ in $^{12}$C, where statistics dominate.
For QV uniform transport is disfavored at $5.1\sigma$ in $^{208}$Pb and $6.3\sigma$ in $^{12}$C already at 1~fb$^{-1}$.
These projections include statistical uncertainties only, with no detector effects, and the resolution in $t$ and the veto on incoherent events must be controlled.

\noindent \textbf{\textit{Outlook and Conclusion:}}
In this Letter, we established a direct connection between nuclear tomography and jet transport.
Because the momentum transfer is conjugate to the impact parameter, the diffraction pattern of the nucleus records where transport takes place.
Jet transport, so far accessible only as an average over the nuclear volume, thereby becomes a quantity that can be tomographically imaged.

Our EIC projections reveal a striking difference between the first two diffraction lobes.
Rescattering lowers the coherent cross section on $^{208}$Pb by more than ten percent across the forward peak at $Q^2=3$~GeV$^2$, well above the projected uncertainties, and its growth with $|t|$ and fall with $Q^2$ distinguish it from leading-twist nuclear effects.
For RKWXZ, with integrated luminosity of 10~fb$^{-1}$ per nucleon, the second diffraction lobe separates transport that follows the nucleon density from uniform transport at more than three standard deviations in both a light and a heavy nucleus, and higher luminosity turns this into a precision measurement.
For QV, 1~fb$^{-1}$ suffices.

Such a measurement would supply a spatially resolved cold-matter reference for transport in the quark-gluon plasma~\cite{JET:2013cls,JETSCAPE:2021ehl}, where the local-density assumption underlies every extraction of $\hat q$.
The framework extends naturally to light nuclei at Jefferson Lab~\cite{CLAS:2017udk}, which together with heavy nuclei at the EIC~\cite{AbdulKhalek:2021gbh} map the growth of the correction with nuclear size.
Coherent exclusive scattering thus opens a new window on the transport properties of nuclear matter.

\noindent \textit{Acknowledgments:} We thank Shohini Bhattacharya and Wei-yao Ke for useful discussions. The work of J.T. was supported by the U.S. Department of Energy, Office of
Science, Office of Nuclear Physics (NP) and Office of Advanced
Scientific Computing Research (ASCR), through the Scientific
Discovery through Advanced Computing (SciDAC) Program's ASCR--NP
partnership and the FASTMath Institute under
Contract No.~DE-AC02-06CH11357. The work I.V. is supported by the US Department of Energy through the Los Alamos National Laboratory. Los Alamos National Laboratory is operated by Triad National Security, LLC, for the National Nuclear Security Administration of the U.S. Department of Energy (Contract No. 89233218CNA000001). 

\bibliography{references}

\end{document}